\documentclass[11pt,a4paper]{article}
\usepackage[margin=27mm]{geometry}
\usepackage{amsmath,amssymb,amsthm,booktabs,mathtools}
\usepackage{natbib,xcolor,tikz,placeins,float}
\usetikzlibrary{arrows.meta,positioning}
\definecolor{deepblue}{HTML}{2458A6}
\definecolor{teal}{HTML}{168C83}
\definecolor{coral}{HTML}{D66B52}
\definecolor{slate}{HTML}{35465C}
\newcommand{\wk}[1]{#1}
\usepackage[colorlinks=true,citecolor=deepblue,linkcolor=deepblue,urlcolor=deepblue]{hyperref}
\hypersetup{pdftitle={Revealed Preference and Probabilistic Sophistication on General State Spaces: A Cumulative Dominance Approach},pdfauthor={Martin Egozcue},pdfkeywords={revealed preference, probabilistic sophistication, cumulative dominance, qualitative probability, Archimedean cancellation}}
\newtheorem{theorem}{Theorem}
\newtheorem{proposition}[theorem]{Proposition}
\newtheorem{corollary}[theorem]{Corollary}
\theoremstyle{definition}\newtheorem{example}{Illustrative example}
\newcommand{\A}{\mathcal A}\newcommand{\F}{\mathcal F}\newcommand{\M}{\mathcal M}\newcommand{\1}{\mathbf 1}
\title{Revealed Preference and Probabilistic Sophistication on General State Spaces:\\ A Cumulative Dominance Approach}
\author{Mart\'in Egozcue\\[3pt]\small Universidad Cat\'olica del Uruguay (UCU), Sede Punta del Este\\\small University of Montevideo, Uruguay}
\date{December 2026}
\definecolor{insightorange}{HTML}{D9A36C}
\definecolor{insightbg}{HTML}{FFF8EE}
\definecolor{insightgreen}{HTML}{386B35}
\begin{document}
\setlength{\emergencystretch}{1.5em}
\maketitle
\begin{abstract}
We characterize when incomplete revealed comparisons between simple acts on an arbitrary state space admit a probabilistically sophisticated weak-order rationalization. Beliefs are finitely additive, consequences are exogenously ordered, and strict first-order stochastic dominance is respected. The characterization combines cumulative dominance with a disjunctive form of Archimedean cancellation. It uses integer inequalities involving event indicators and does not require a preassigned qualitative probability order. Finite-subset rationalizability suffices on finite event algebras but not on general ones. On arbitrary algebras it instead guarantees an ordered-field-valued probabilistic rationalization. For finite data we give an exact exponential-time linear-programming and graph algorithm, polynomial for a fixed number of partition cells, and prove NP-completeness for abstract pairwise data with growing state and consequence sets, even for disjoint strict comparisons and at most four consequences per act. Finite data also admit a numerical rationalization whenever they admit an ordinal one. An appendix reconstructs the mathematical strategy and the scope of the AI-assisted verification.
\end{abstract}
\noindent\textbf{Keywords:} revealed preference; probabilistic sophistication; cumulative dominance; qualitative probability; Archimedean cancellation.\\
\textbf{JEL classification:} D81, C60.\\
\textbf{MSC 2020:} 91B06 (primary), 91B08, 91B16 (secondary).

\section{Introduction}
Suppose that an individual chooses one uncertain monetary prospect over another. Does the choice reveal that one event is more likely than another? For binary acts the answer is often immediate. With three consequences, however, a single choice may be compatible with several different comparisons of event probabilities. The difficulty is not merely to recover probabilities from binary choices, but to find probabilities that make all the observed choices compatible with stochastic dominance.

\citet{sarin} establish a general characterization of probabilistic sophistication for complete preferences. Their Theorem 5 combines cumulative dominance with the qualitative probability representation of \citet{chateauneuf}. \wk{Taking a weak order as primitive, it characterizes probabilistic sophistication in full generality, including infinite state spaces. For weak orders the characterization problem is therefore fully solved, and nothing below adds to it.} The question addressed here is different: what if the analyst observes only some comparisons, and must determine whether they can be completed to a probabilistically sophisticated preference? \wk{Section~\ref{sec:qp} relates our answer to the route through their Theorem~5.}

Our approach retains the distinction between beliefs and preferences over distributions familiar from \citet{machina}. Unlike a representation theorem for intrinsically incomplete preferences, the problem here is whether incomplete \emph{observations} admit a complete rationalization. The intended conclusion is a weak order, not necessarily a real-valued utility function; the latter is a separate issue on infinite domains. The distinction between incomplete observations and intrinsically incomplete preferences is important when comparing our problem with \citet{karni}. Our data are pairs of acts, not choices from price-defined budget sets. Thus our complexity result does not settle the corresponding market-data question discussed by \citet{echenique}. In the market-data literature, \citet{epstein} identifies a restriction on asset demands implied by probability-based preferences, while \citet{es} characterize risk-averse subjective expected utility and discuss probabilistic sophistication in their Section 5. Our pairwise data need not arise from linear budgets. \citet{freer} obtain numerical extensions for revealed preference on separable partially ordered spaces; our finite-data construction below gives an explicit extension for dominance on distributions at a fixed belief, preserving observed weak comparisons and indifferences.

Our main theorem (Theorem~\ref{th:main}) uses Disjunctive Archimedean Cancellation (DAC; see Section~\ref{sec:dac} and Eq.~\eqref{eq:dac}). Classical qualitative probability results, including \citet{kps,scott,cj,chateauneuf}, supply the mathematical background. We also give an exact finite-data algorithm (Theorem~\ref{th:finite}), establish NP-completeness even for sparse observations (Theorem~\ref{th:np}), and distinguish finite consistency from global real-probability rationalizability (Theorem~\ref{th:field}).

Related approaches to partial likelihood information include \citet{alonlehrer}, who use cancellation to obtain a unanimity representation by a set of priors, and \citet{hti2016}, who compare generalized and standard cancellation on incomplete comparative probability relations. \citet{hti2018} characterize the probabilistically justified extension of partial event comparisons on finite spaces. These approaches take comparisons between events as their starting point; here the observations concern acts, and the event comparisons needed for a single rationalizing belief need not be given. \citet{kopylov} derives subjective probability on restricted domains of risky events, whereas our restriction concerns the available observations rather than the domain on which a rationalizing belief is defined.

A closely related contribution is \citet{caradonna}, who characterize revealed preference rationalizability under invariance restrictions. For a fixed probability, our cycle criterion is an instance of the classical extension problem of \citet{richter,suzumura}, and can be viewed within their framework by taking the identity transformation and adjoining the weak and strict dominance comparisons. Their application to qualitative probability on finite state spaces also uses cancellation. Their notions of broken cycles and forbidden subrelations are conceptually related to our potential cycles. Our observations, however, concern arbitrary simple acts, and the dominance relation itself depends on an unknown belief. The specific contribution here is the disjunctive cancellation condition with globally fixed Archimedean margins on arbitrary event algebras; we do not claim novelty for the underlying order-extension or separation tools.

A related methodological precedent is \citet{fhm}, who axiomatize Boolean combinations of linear probability inequalities and establish NP-completeness of probabilistic satisfiability. Our finite feasibility problem uses inequalities of this general kind. The specific issue here is how to derive the disjunctions from revealed comparisons and cumulative dominance, and how to impose positive margins consistently across finite subsystems on an arbitrary event algebra. The hardness result below establishes NP-completeness for the restricted class of instances generated by pairwise preference observations, rather than for arbitrary probabilistic formulas.

A companion paper, \citet{ego2026a}, studies finite datasets of choices from linear budgets on a finite state space under strictly positive beliefs. Both papers use the exclusion of strict cycles combining revealed comparisons and stochastic dominance. The companion paper reduces budget comparisons to a finite grid and exploits the geometry of event-probability orderings; it also establishes numerical rationalization continuous on the space of acts. Here we instead treat abstract pairwise observations on arbitrary event algebras, develop disjunctive Archimedean cancellation, and study the complexity of the pairwise problem. The results are complementary; the complexity classification here does not establish the complexity of the budget-data test.

\subsection*{Proof strategy and methodological contribution}
The starting point is classical: cumulative dominance constrains a rationalizing preference, and the absence of a cycle containing a strict edge in the combined comparison relation permits an order extension (Theorem~\ref{th:cycle}). The difficulty with incomplete observations is that the event-probability comparisons needed to avoid a contradiction are not specified by the data. Example~\ref{ex:three} below illustrates why imposing a single conjunction of linear restrictions is insufficient.

The key construction is to work with \emph{potential cycles} (defined in Section~\ref{sec:dac}), rather than to impose a predetermined qualitative probability order. Each cycle generates a disjunction of admissible alternatives: either some hypothetical dominance edge is broken by a strictly reversed tail-probability comparison, or, if there is no strict revealed edge, all hypothetical dominance edges are distributional equalities. This converts a global order-extension problem into a family of finite disjunctive feasibility problems.

The passage to arbitrary event algebras requires a further step. Strict inequalities are replaced by closed inequalities with positive margins chosen once for each cycle. The margins are fixed globally, whereas the alternatives may be selected separately for each finite family of cycles. Within each selected branch, classical Scott-type separation (\citealp{scott}; Proposition~\ref{pr:finite}) eliminates the probability variables through integer cancellation inequalities. Compactness then produces a single finitely additive probability satisfying all cycle restrictions, and the order-extension argument completes the rationalization.

Thus the methodological contribution claimed here is the formulation of cycle-specific rupture and equality alternatives together with this quantifier structure for the margins and the cancellation tests. Neither linear separation, Archimedean bounds, compactness, nor order extension is claimed as new in itself. The resulting condition, DAC, is a characterization for incomplete observations; it is not a new characterization of complete preferences or a claim of novelty for disjunctive feasibility methods in general. The finite-data algorithm and the specific reduction establishing NP-completeness are separate contributions. Figure~\ref{fig:strategy} later summarizes the proof of the main characterization.

We begin with a small example that explains why ordinary conjunctive cancellation is not enough.
\begin{example}[One choice, two possible explanations]\label{ex:three}
Let $S=\{s_1,s_2,s_3\}$ and consider
\[
\begin{array}{c|ccc}\toprule &s_1&s_2&s_3\\\midrule f&2&0&1\\g&1&2&0\\\bottomrule\end{array}
\]
Suppose $f$ is strictly preferred to $g$, written $f\succ g$. Let $\mu$ denote a candidate subjective probability and write $p_i=\mu(\{s_i\})$. The upper-tail probabilities (probabilities of receiving at least the stated payoff) at thresholds 2 and 1 are respectively $(p_1,p_1+p_3)$ for $f$ and $(p_2,p_1+p_2)$ for $g$. Thus $g$ weakly dominates $f$ exactly when $p_2\ge p_1$ and $p_2\ge p_3$. The strict observation is compatible with a stochastic-dominance-monotone weak order exactly when
\begin{equation}\label{eq:or} p_1>p_2\quad\text{or}\quad p_3>p_2.\end{equation}
Indeed, if neither inequality holds, dominance contradicts the observation, including the case of identical distributions. Otherwise the observed strict edge and dominance relation are consistent. This also follows from Theorem~\ref{th:cycle} below.

The two vectors $(.50,.49,.01)$ and $(.01,.49,.50)$ satisfy the condition. Their midpoint $(.255,.49,.255)$ does not. Thus the feasible belief set need not be convex, even with a single strict observation. A single system of conjunctive linear inequalities in the probability vector cannot describe this set.
\end{example}
\begin{figure}[H]
\centering
\begin{tikzpicture}[scale=5.5]
\coordinate (a) at (0,0); \coordinate (b) at (.5,.866); \coordinate (c) at (1,0);
\fill[teal!20] (a)--(.25,.433)--(.5,.288667)--(.75,.433)--(c)--cycle;
\fill[coral!25] (b)--(.25,.433)--(.5,.288667)--(.75,.433)--cycle;
\draw[slate,thick] (a)--(b)--(c)--cycle;
\draw[coral,thick,dashed] (.25,.433)--(.5,.288667)--(.75,.433);
\node[below] at (a) {$p_1=1$};\node[above] at (b) {$p_2=1$};\node[below] at (c) {$p_3=1$};
\coordinate (u) at (.255,.42434);\coordinate (v) at (.745,.42434);\draw[slate,dotted,thick] (u)--(v);\fill[teal] (u) circle (.009) (v) circle (.009);\fill[coral] (.5,.42434) circle (.009);
\node[font=\small] at (.5,.12) {Feasible};\node[font=\small] at (.5,.63) {Infeasible};
\end{tikzpicture}
\caption{The belief simplex in Example~\ref{ex:three}. The teal region satisfies at least one strict inequality in \eqref{eq:or}; the dashed boundary belongs to the excluded region. Two feasible beliefs can have an infeasible midpoint.}
\end{figure}
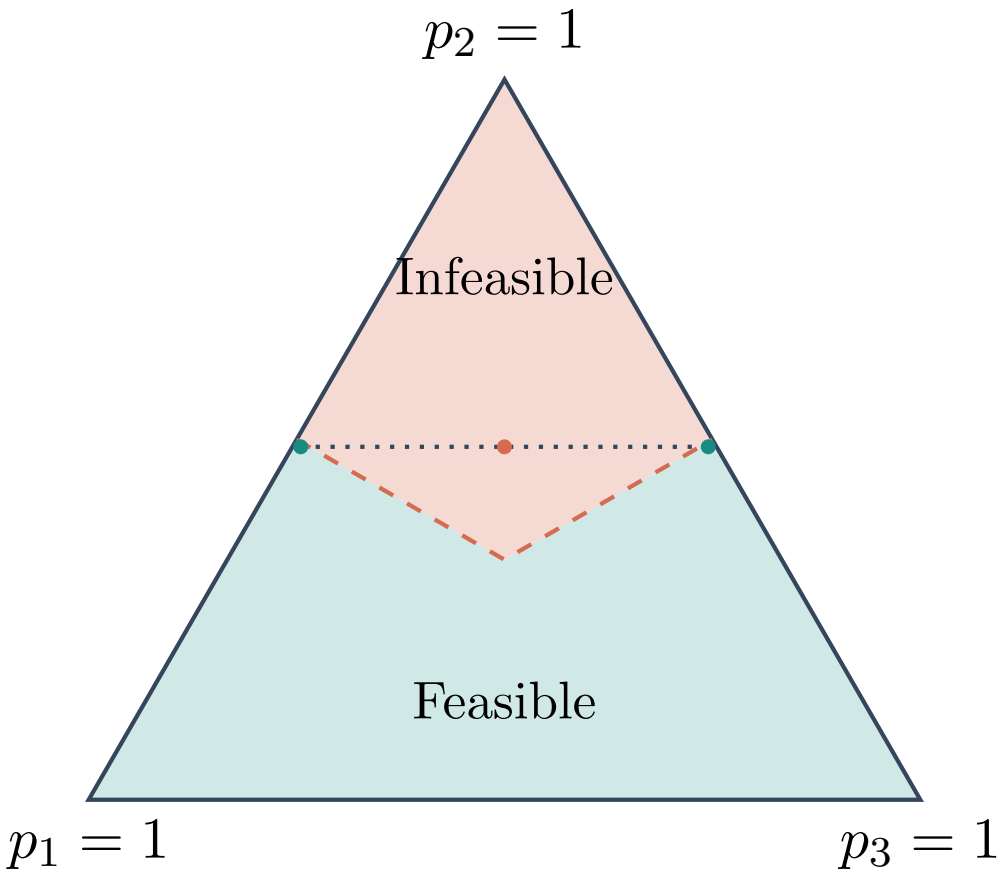

\paragraph{An illustrative investment example.} Interpret the three states in Example~\ref{ex:three} as recession, stability and expansion, and multiply the payoffs by five to obtain percentage returns. Suppose the investor makes the following three hypothetical choices (the first is the choice in Example~\ref{ex:three}), recorded in separate tasks with different payoff ranges. In the table, $X\succ Y$ means that the investor is observed to strictly prefer act $X$ to act $Y$:
\[
\begin{array}{c|rrr|l}\toprule
 &\text{Recession}&\text{Stability}&\text{Expansion}&\text{Observation}\\\midrule
 A&10&0&5&A\succ B\\ B&5&10&0&\\
 C&20&25&20&C\succ D\\ D&25&20&20&\\
 E&30&35&30&E\succ F\\ F&30&30&35&\\\bottomrule
\end{array}
\]
The second task requires $p_2>p_1$, and the third requires $p_2>p_3$, by dominance of binary distributions. Because the payoff ranges of the three tasks are disjoint and ordered, every dominance edge between tasks points from the higher range to the lower range; no revealed edge crosses tasks. Thus no additional forbidden cycle can cross tasks. After two choices the exact feasible region is $p_3>p_2>p_1$; after three it is empty. These are hypothetical observations, not empirical investment data. No expected-utility assumption is needed.

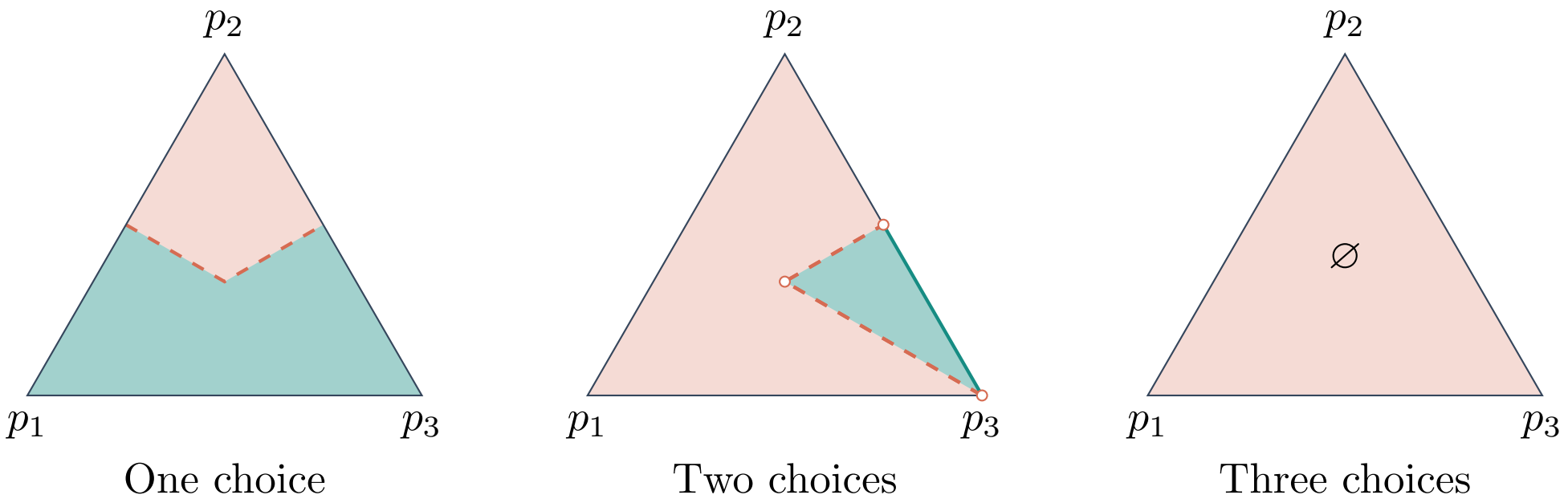
\begin{figure}[H]
\centering
\begin{tikzpicture}[scale=3.25,font=\small]
\foreach \j in {0,1,2}{
\begin{scope}[xshift={1.42*\j cm}]
\fill[coral!24] (0,0)--(.5,.8660254)--(1,0)--cycle;
\ifnum\j=0
\fill[teal!40] (0,0)--(.25,.4330127)--(.5,.2886751)--(.75,.4330127)--(1,0)--cycle;
\draw[coral,dashed,thick] (.25,.4330127)--(.5,.2886751)--(.75,.4330127);
\fi
\ifnum\j=1
\fill[teal!40] (.5,.2886751)--(.75,.4330127)--(1,0)--cycle;
\draw[coral,dashed,thick] (1,0)--(.5,.2886751)--(.75,.4330127);
\fi
\ifnum\j=2 \node at (.5,.35) {$\varnothing$};\fi
\draw[slate] (0,0)--(.5,.8660254)--(1,0)--cycle;
\ifnum\j=1
\draw[teal,thick] (.75,.4330127)--(1,0);
\draw[coral,dashed,thick] (1,0)--(.5,.2886751)--(.75,.4330127);
\foreach \x/\y in {1/0,.5/.2886751,.75/.4330127}{\draw[coral,fill=white] (\x,\y) circle (.013);}
\fi
\node[above] at (.5,.8660254) {$p_2$};\node[below] at (0,0) {$p_1$};\node[below] at (1,0) {$p_3$};
\node[below] at (.5,-.13) {\ifcase\j One choice\or Two choices\or Three choices\fi};
\end{scope}}
\end{tikzpicture}
\caption{Sequential restrictions on subjective beliefs. Teal denotes feasible beliefs; dashed edges are excluded. The second region requires $p_3>p_2>p_1$, so its three vertices are excluded. No belief survives all three choices.}
\end{figure}

The example illustrates the distinction between testing a single comparison and finding a common belief for all comparisons. We now turn to the general formulation.

\section{Framework}
Let $S\ne\varnothing$ and let $\A$ be an algebra of subsets of $S$. The act space $\F$ consists of all real-valued, measurable simple functions. Observations are relations $P\subseteq R\subseteq\F\times\F$, where $R$ denotes required weak comparisons and $P$ required strict comparisons. In examples we write $f\succ g$ for $(f,g)\in P$ and $f\succeq g$ for $(f,g)\in R$; these symbols denote observed comparisons, not necessarily a complete preference. Neither relation is assumed complete. Indifference observations are recorded by two weak comparisons. No inference of strict preference from the mere absence of a reverse observation is made.

Let $\M$ denote the finitely additive probabilities on $\A$. For $\mu\in\M$ write $L_\mu(f)$ for the finite-support distribution of $f$. For an act $f$ and threshold $t$, write $T_\mu(f,t)=\mu(\{f\ge t\})$: the probability of receiving at least $t$. For a pair of acts let $J(f,g)$ be the union of their finite ranges, and put
\[
d_{fg,t}=\1_{\{f\ge t\}}-\1_{\{g\ge t\}},\qquad t\in J(f,g).
\]
Write $fD_\mu g$ when $T_\mu(f,t)\ge T_\mu(g,t)$ for every $t\in J(f,g)$. Equivalently, $\mu(d_{fg,t})\ge0$ at each such threshold, where $\mu(h)$ denotes the integral of a simple function. The indicator notation is needed only for cancellation. Write $D_\mu^+$ for the asymmetric part of $D_\mu$. These are weak and strict first-order stochastic dominance, respectively.

A rationalization is a probability $\mu$ and a weak order on $L_\mu(\F)$ preserving $R$ weakly and $P$ strictly and strictly respecting first-order dominance. Strict dominance is imposed explicitly; this specifies the version of probabilistic sophistication studied here. Following \citet{karniind}, we distinguish a probability that rationalizes choices from the decision maker's actual beliefs. Our characterization concerns the former. The consequence order is exogenously given by the usual order on real numbers; we do not infer it from choices between constant acts. The ordinal cycle and cancellation arguments also apply to simple acts taking values in any linearly ordered consequence set. Null events are allowed. We do not require expected utility, full support, or continuity of utility.

\section{From incomplete comparisons to cycles}
The following result isolates the ordinal part of the problem. It is a classical revealed-preference extension criterion \citep{richter,suzumura,caradonna}; we give a self-contained proof using the order-extension theorem of \citet{szpilrajn}.
The order of the two steps matters. One could first complete the observed relation and then apply cumulative dominance. Instead, we proceed as follows:
\[
\begin{array}{c@{\quad\longrightarrow\quad}c@{\quad\longrightarrow\quad}c}
\text{Observations}&\text{Belief without forbidden cycles}&\text{Complete extension}
\end{array}
\]
The last step is supplied by the order-extension theorem; no search over completions is needed.

\begin{theorem}[Cumulative dominance extension]\label{th:cycle}
For a fixed $\mu\in\M$, a rationalization exists if and only if no finite directed cycle in $R\cup D_\mu$ contains an edge in $P\cup D_\mu^+$.
\end{theorem}
\begin{proof}
Necessity is immediate from transitivity of a weak order and preservation of strict comparisons. For sufficiency let $T$ be the reflexive transitive closure of $R\cup D_\mu$. Identify $f$ and $g$ whenever both $fTg$ and $gTf$. The resulting quotient carries a partial order. No required strict edge has endpoints in the same equivalence class, by the cycle hypothesis. Extend the partial order to a linear order and pull it back to acts. Equal distributions generate dominance edges in both directions, so the pulled-back order factors through $L_\mu$. The strict edges are preserved, as required.
\end{proof}

\begin{example}[An Ellsberg-type contradiction]
Let $R_0,B_0,Y_0$ be three disjoint events partitioning the state space. Suppose the observations are $\1_{R_0}\succ\1_{B_0}$ and $\1_{B_0\cup Y_0}\succ\1_{R_0\cup Y_0}$. The first strict comparison requires $\mu(R_0)>\mu(B_0)$: otherwise reverse weak dominance creates a forbidden two-edge cycle. The second requires $\mu(B_0)+\mu(Y_0)>\mu(R_0)+\mu(Y_0)$, which contradicts the first. Thus no common belief rationalizes these observations. This familiar illustration (see also \citealp{caradonna}) shows how the cycle test detects a classical violation rather than only constructed numerical examples.
\end{example}

\begin{example}[A contradiction requiring several observations]
On two equally likely states let $a=(0,6)$, $b=(2,3)$, $c=(2,4)$, and $d=(-1,5)$. Observe $b\succ a$ and $d\succeq c$. Now $aD_\mu^+d$ and $cD_\mu^+b$, while $a,b$ are incomparable and $c,d$ are incomparable. The cycle $b\to a\to d\to c\to b$ prevents rationalization at this probability, although each observation alone is compatible with it.
\end{example}
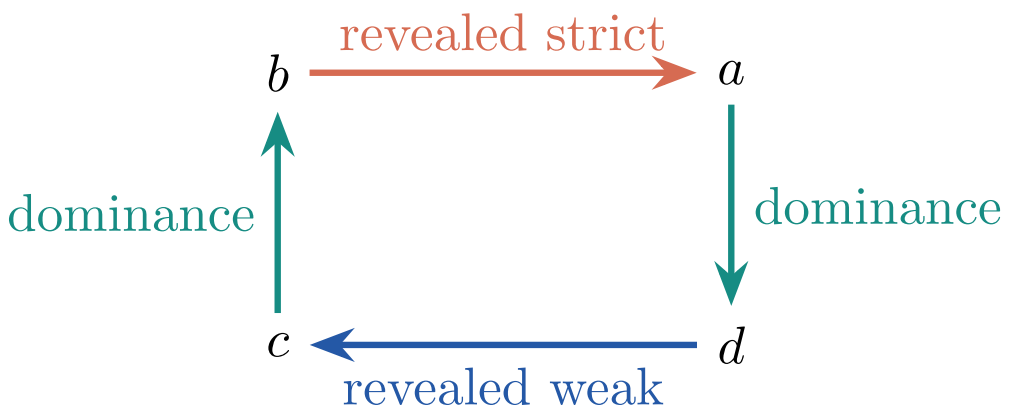
\begin{figure}[H]
\centering
\begin{tikzpicture}[>=Stealth, every node/.style={font=\small}]
\node (b) at (0,0) {$b$};\node (a) at (3,0) {$a$};\node (d) at (3,-1.8) {$d$};\node (c) at (0,-1.8) {$c$};
\draw[->,coral,very thick] (b)--node[above]{revealed strict}(a);
\draw[->,teal,very thick] (a)--node[right]{dominance}(d);
\draw[->,deepblue,very thick] (d)--node[below]{revealed weak}(c);
\draw[->,teal,very thick] (c)--node[left]{dominance}(b);
\end{tikzpicture}
\caption{A cycle can arise from the interaction of individually compatible observations and dominance.}
\end{figure}
Theorem~\ref{th:cycle} leaves the probability unspecified. We can therefore express the existence question as a search over beliefs.

\begin{corollary}\label{co:exist}
The data admit a rationalization if and only if some $\mu\in\M$ avoids every forbidden cycle of Theorem~\ref{th:cycle}.
\end{corollary}
\begin{proof}
Apply Theorem~\ref{th:cycle} to each candidate probability and quantify existentially over $\mu\in\M$.
\end{proof}
Although the cycle condition is stated on all acts, the observations involve only their endpoints. The following reduction makes the search more economical.
\begin{proposition}[Restriction to observed acts]\label{pr:obs}
Let $O$ be the set of endpoints of revealed comparisons. For fixed $\mu$, it suffices to check the cycle condition on $O$.
\end{proposition}
\begin{proof}
A forbidden closed walk cannot consist exclusively of dominance edges, since dominance is transitive and its strict part propagates along weak dominance chains. Label its edges as revealed or dominance, preserving at least one strict edge. Collapse each maximal dominance chain between revealed edges to one dominance edge. Its endpoints are observed, and strictness is preserved whenever the chain contains a strict edge. The resulting closed walk on $O$ contains a strict edge; that edge belongs to a simple directed cycle (allowing loops). Necessity of the restricted condition is immediate.
\end{proof}

\section{Finite data: an exact test and its complexity}
The restriction just proved makes the finite-data problem independent of the size of the original state space. Let $O$ contain $m$ acts and let $B_1,\ldots,B_K$ be the nonempty cells of their common level-set partition. Each tail difference between any two acts in $O$ is constant on every cell. Write $d_\ell\in\{-1,0,1\}^K$ for the distinct nonzero vectors of these differences, $1\le\ell\le H$.
\begin{theorem}[Rationalization of finite data]\label{th:finite}
For finite data, rationalizability is equivalent to the existence of a probability supported on at most $K$ states, and to the existence of a feasible sign pattern of the $H$ tail differences whose induced dominance graph on $O$ has no forbidden cycle.
\end{theorem}
\begin{proof}
A rationalizing probability induces cell masses $p_k=\mu(B_k)$. Selecting one representative per cell and placing mass $p_k$ there preserves all observed distributions. Proposition~\ref{pr:obs} therefore preserves rationalizability. Conversely, such a supported probability is a probability on the original algebra. The signs determine weak and strict dominance on $O$, so the remaining equivalence follows from the same proposition and Theorem~\ref{th:cycle}.
\end{proof}
For each $\sigma\in\{-1,0,1\}^H$, solve
\[
\begin{aligned}
\max\ &\epsilon\\
\sigma_\ell d_\ell^\top p&\ge\epsilon &&(\sigma_\ell\ne0),\\
d_\ell^\top p&=0 &&(\sigma_\ell=0),\\
\sum_k p_k&=1,\quad p_k\ge0,\quad 0\le\epsilon\le1.
\end{aligned}
\]
A pattern is realizable exactly when the program is feasible with positive optimum. For each realizable pattern, form the graph of revealed and dominance edges, marking every required strict edge. A forbidden cycle exists exactly when a strict edge has both endpoints in the same strongly connected component. This yields an exact algorithm with at most $3^H$ linear programs and graph tests. The bound is exponential in $H$, not a claim of practical efficiency. For explicitly tabulated finite states and rational consequences, a sign pattern is a polynomial-size certificate; rational linear programming and strongly connected components verify it in polynomial time. Full support, if required, is tested by adding $p_k\ge\epsilon$ for each nonempty partition cell. On an explicitly finite state space, positive cell masses can be split positively among all states of each cell.

When the number of economic scenarios is small, the exponential bound can be replaced by a polynomial-time guarantee.
\begin{corollary}[Fixed partition complexity]\label{co:fixed}
For explicitly encoded finite data, rationalizability is decidable in polynomial time when the number $K$ of partition cells is fixed, also with full support on a finite state space.
\end{corollary}
\begin{proof}
There are at most $3^K-1$ distinct nonzero tail-difference vectors, since their entries belong to $\{-1,0,1\}$. Thus the algorithm performs at most $3^{3^K-1}$ linear programs and graph tests, a constant for fixed $K$. Constructing the partition, computing tail differences and forming the graph require polynomial time in the explicitly encoded input. The same argument applies with the additional positive-cell constraints.
\end{proof}
A sharper bound follows by enumerating realizable sign patterns incrementally. Up to sign there are at most $N=(3^K-1)/2$ distinct hyperplanes. Including the $K$ coordinate hyperplanes, the number of relatively open faces of the arrangement in $\mathbb R^K$ is at most $(N+K+1)^{O(K)}$: choose at most $K$ independent hyperplanes defining the span of a face, then count full-dimensional regions of the induced arrangement in that span using the standard hyperplane region bound. Intersecting with the simplex cannot split a face. At each incremental step retain only feasible sign patterns, testing each of the three extensions by linear programming as above. This gives $3^{O(K^2)}$ linear programs and graph tests, up to polynomial factors in the input size, including patterns on lower-dimensional faces. It is a fixed-parameter bound in $K$, not a practical bound for large $K$. The hyperplanes partition the probability simplex into relatively open faces, on each of which the graph is constant. The unrestricted hardness result below therefore concerns growing partition dimension.

The preceding algorithm tests ordinal rationalization. For finite monetary data, we can also obtain a numerical utility without changing the beliefs.
\begin{proposition}[Numerical utility for finite data]\label{pr:finiteutility}
For finite observations with real consequences, every rationalizing probability admits a real-valued rationalizing utility on its induced distributions, strictly increasing under first-order dominance.
\end{proposition}
\begin{proof}
Fix the probability. Assign integer ranks $r_i$ to the finitely many distinct observed distributions $L_i$ using a rationalizing weak order. Let $v(L)=\int\phi(x)\,dL(x)$ for a strictly increasing function $\phi:\mathbb R\to(0,1)$. This is strictly increasing under strict dominance. Set $a_i=r_i-v(L_i)/2$. If $L_i$ strictly dominates $L_j$, then $r_i-r_j\ge1$, hence $a_i>a_j$. Choose $b<\min_i a_i$ and define
\[
U(L)=\tfrac12v(L)+\max\bigl(\{b\}\cup\{a_i:L D L_i\}\bigr),
\]
where $D$ denotes weak dominance on distributions. The maximum term is weakly increasing under dominance and equals $a_i$ at $L_i$. Thus $U(L_i)=r_i$ and $U$ strictly respects dominance everywhere. With no observations, use $v$ alone.
\end{proof}

\paragraph{Idea of the complexity proof.} The disjunction in Example~\ref{ex:three} resembles a Boolean clause: at least one inequality must hold. We exploit this by assigning two states to each Boolean variable. The sign of their probability difference encodes its truth value. Three successive payoff thresholds encode the three literals of a clause. Finally, placing different clauses in disjoint payoff ranges prevents dominance cycles between clauses. The same belief must satisfy every clause, just as a single truth assignment must satisfy a Boolean formula.

\begin{figure}[H]
\centering
\begin{tikzpicture}[>=Stealth, every node/.style={font=\small}]
\foreach \j/\col in {1/deepblue,2/teal,3/coral}{
\pgfmathsetmacro{\yy}{1.15*\j}
\draw[rounded corners,fill=\col!12,draw=\col] (0,\yy) rectangle (8,\yy+.85);
\node[anchor=west] at (.2,\yy+.42) {Clause $C_{\j}$};
\foreach \k in {0,1,2,3}{\pgfmathtruncatemacro{\val}{4*\j+\k}\node at (3+1.35*\k,\yy+.42) {$\val$};}}
\draw[->,thick,slate] (8.5,4.3)--(8.5,1.15) node[midway,right,align=left]{Dominance\\direction};
\end{tikzpicture}
\caption{Disjoint consequence blocks in the 3-SAT reduction. Each block has four available consequences; the common consequence set grows with the number of clauses.}\label{fig:blocks}
\end{figure}
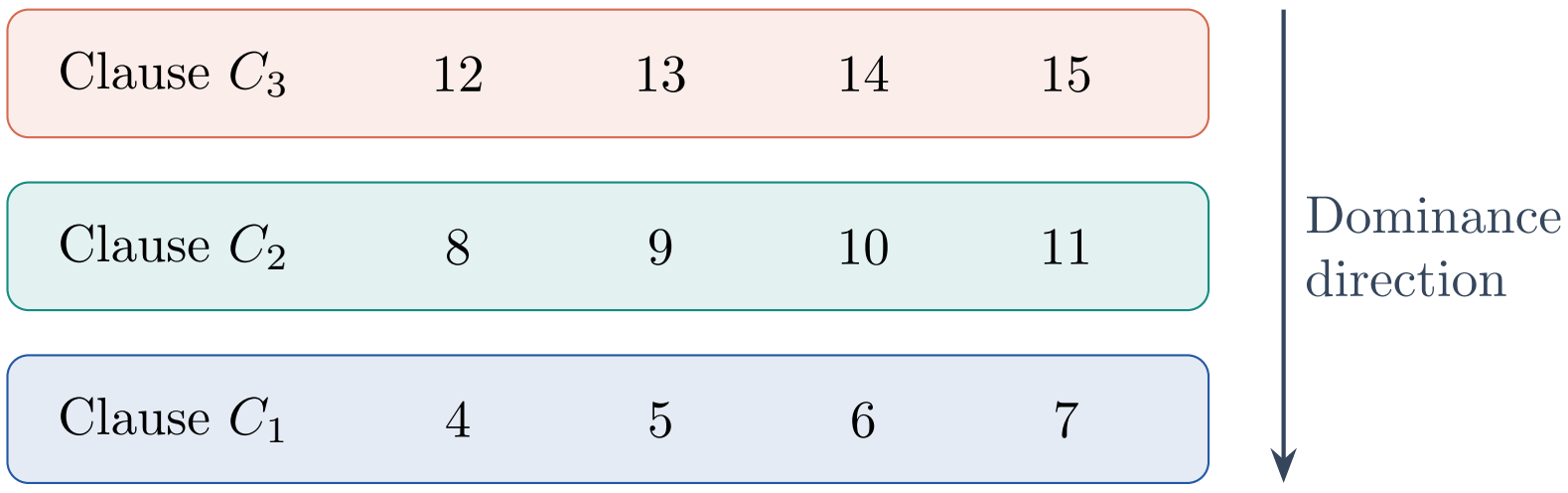

The exponential search above raises a natural question: is the difficulty an artifact of our algorithm? The following reduction shows that a polynomial-time algorithm for unrestricted finite data would imply $\mathrm P=\mathrm{NP}$.
\begin{theorem}[NP-completeness]\label{th:np}
For explicitly tabulated finite states and rational consequences, deciding rationalizability is NP-complete, even if the observations consist of disjoint strict pairs, each act takes at most four distinct consequences, and beliefs must have full support. The result holds both for weak-order and real-valued utility rationalization without continuity requirements.
\end{theorem}
\begin{proof}
Membership in NP follows from the sign-pattern certificate above and Proposition~\ref{pr:finiteutility}. Reduce from 3-SAT with three distinct variables in each clause. For $n$ variables use $2n$ states $s_i^+,s_i^-$, with masses $p_i^+,p_i^-$. A positive literal $x_i$ has difference $d(x_i)=p_i^+-p_i^-$; a negative literal has $d(\neg x_i)=-d(x_i)$.

For clause $C_j=(\ell_1\lor\ell_2\lor\ell_3)$ construct two acts $f_j,g_j$. For literal $\ell_r$ on variable $i$, put $(f_j,g_j)=(r,r-1)$ at its positive-literal state (the state $s_i^+$ for $x_i$, $s_i^-$ for $\neg x_i$), and $(r-1,r)$ at the other state. At unused states both acts are zero. The distinct-variable restriction makes these assignments unambiguous. At threshold $r$, the tail difference is exactly $d(\ell_r)$: pairs assigned to lower thresholds contribute zero, and pairs assigned to higher thresholds contribute equally. Observe the strict comparison $F_j P G_j$, where $F_j=4j+f_j$ and $G_j=4j+g_j$.

At a fixed belief this pair is consistent precisely when $G_j$ does not weakly dominate $F_j$, or equivalently some $d(\ell_r)>0$. Between different clause blocks every dominance edge points from the higher block to the lower one; revealed edges stay within blocks. Hence no forbidden cycle can cross blocks, by Proposition~\ref{pr:obs}.

Given a satisfying assignment, choose $(p_i^+,p_i^-)=(2,1)/(3n)$ for true variables and $(1,2)/(3n)$ for false variables. All masses are positive and sum to one. Every clause passes the cycle test, so a rationalization exists. Conversely, a rationalizing belief satisfies at least one strict literal inequality per clause. Set $x_i$ true if $p_i^+>p_i^-$, false if $p_i^+<p_i^-$, and assign ties arbitrarily. Each clause has a true literal. The construction has $2n$ states, $2M$ acts and $M$ strict observations for $M$ clauses; payoffs have $O(\log(M+1))$ bits. It is polynomial in the formula size. The proof also establishes hardness without the full-support requirement.
\end{proof}
\begin{example}[A clause encoded by one strict comparison]
For $x_1\lor\neg x_2\lor x_3$, the unshifted acts are
\[
\begin{array}{c|rrrrrr}\toprule &s_1^+&s_1^-&s_2^+&s_2^-&s_3^+&s_3^-\\\midrule f&1&0&1&2&3&2\\g&0&1&2&1&2&3\\\bottomrule\end{array}
\]
The strict observation requires $p_1^+>p_1^-$ or $p_2^->p_2^+$ or $p_3^+>p_3^-$. Figure~\ref{fig:blocks} shows why distinct clause comparisons do not interfere.
\end{example}
\FloatBarrier
The hardness result concerns abstract binary observations, not budget-set choice data, and does not establish hardness with a common fixed four-element consequence set. It also does not require expected utility or continuity. These distinctions matter for interpreting the result.

\section{Disjunctive Archimedean cancellation}\label{sec:dac}
\begin{figure}[H]
\centering
\begin{tikzpicture}[scale=4,font=\small]
\foreach \j in {0,1}{
\begin{scope}[xshift={1.35*\j cm}]
\fill[coral!15] (0,0)--(.5,.8660254)--(1,0)--cycle;
\ifnum\j=0
\fill[deepblue!35] (0,0)--(.25,.4330127)--(1,0)--cycle;
\else
\fill[teal!40] (0,0)--(.75,.4330127)--(1,0)--cycle;
\fi
\draw[slate] (0,0)--(.5,.8660254)--(1,0)--cycle;
\ifnum\j=0
\draw[deepblue,dashed,thick] (.25,.4330127)--(1,0);
\foreach \x/\y in {.25/.4330127,1/0}{\draw[deepblue,fill=white] (\x,\y) circle (.01);}
\else
\draw[teal,dashed,thick] (0,0)--(.75,.4330127);
\foreach \x/\y in {0/0,.75/.4330127}{\draw[teal,fill=white] (\x,\y) circle (.01);}
\fi
\node[above] at (.5,.8660254) {$p_2$};
\node[below] at (0,0) {$p_1$};\node[below] at (1,0) {$p_3$};
\node[below] at (.5,-.12) {\ifnum\j=0 $p_1>p_2$\else $p_3>p_2$\fi};
\end{scope}}
\end{tikzpicture}
\caption{The two convex alternatives behind the first investment choice. Dashed boundaries and open circles are excluded. The union of the shaded blue and teal regions is the feasible set in the first panel of the preceding investment illustration.}
\label{fig:branches}
\end{figure}
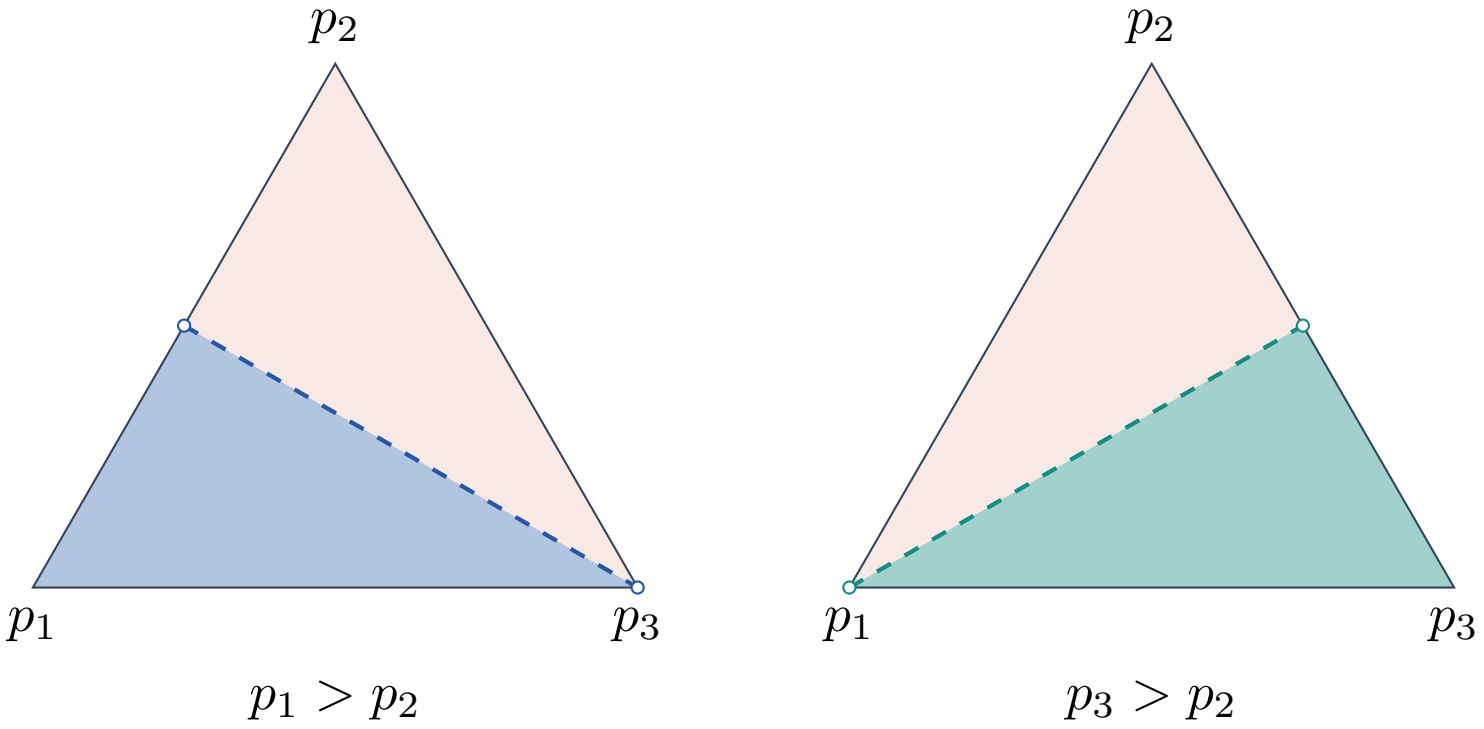

\paragraph{The idea behind the proof.} Return to the investment example. The first choice allows either $p_1>p_2$ or $p_3>p_2$. The union is nonconvex, but each alternative separately is convex. Figure~\ref{fig:branches} isolates these alternatives. The second choice requires $p_2>p_1$, eliminating the first branch; the third requires $p_2>p_3$, eliminating the second. Adding the conflicting inequalities in either branch gives a contradiction. This is the simplest instance of an integer cancellation certificate.

\begin{figure}[H]
\centering
\begin{tikzpicture}[>=Stealth,node distance=4mm, every node/.style={font=\small}, stepbox/.style={draw=slate,rounded corners,align=center,text width=10cm,inner sep=5pt}]
\node[stepbox,fill=deepblue!9] (a) {Observed comparisons and potential forbidden cycles};
\node[stepbox,fill=coral!10,below=of a] (b) {Choose a rupture or, when permitted, distributional equalities};
\node[stepbox,fill=teal!10,below=of b] (c) {Fix positive margins for ruptures; obtain closed linear constraints};
\node[stepbox,below=of c] (d) {Integer cancellation tests for each finite selection of alternatives};
\node[stepbox,fill=deepblue!9,below=of d] (e) {Compactness: one probability satisfies all cycle restrictions};
\node[stepbox,fill=teal!10,below=of e] (f) {No forbidden cycles; extend to a probabilistically sophisticated weak order};
\foreach \u/\v in {a/b,b/c,c/d,d/e,e/f}{\draw[->,slate,thick] (\u)--(\v);}
\end{tikzpicture}
\caption{Strategy of the sufficiency proof. Margins are fixed globally, while alternatives may be selected separately for each finite family of cycles. The reverse implication starts from a rationalizing probability.}
\label{fig:strategy}
\end{figure}
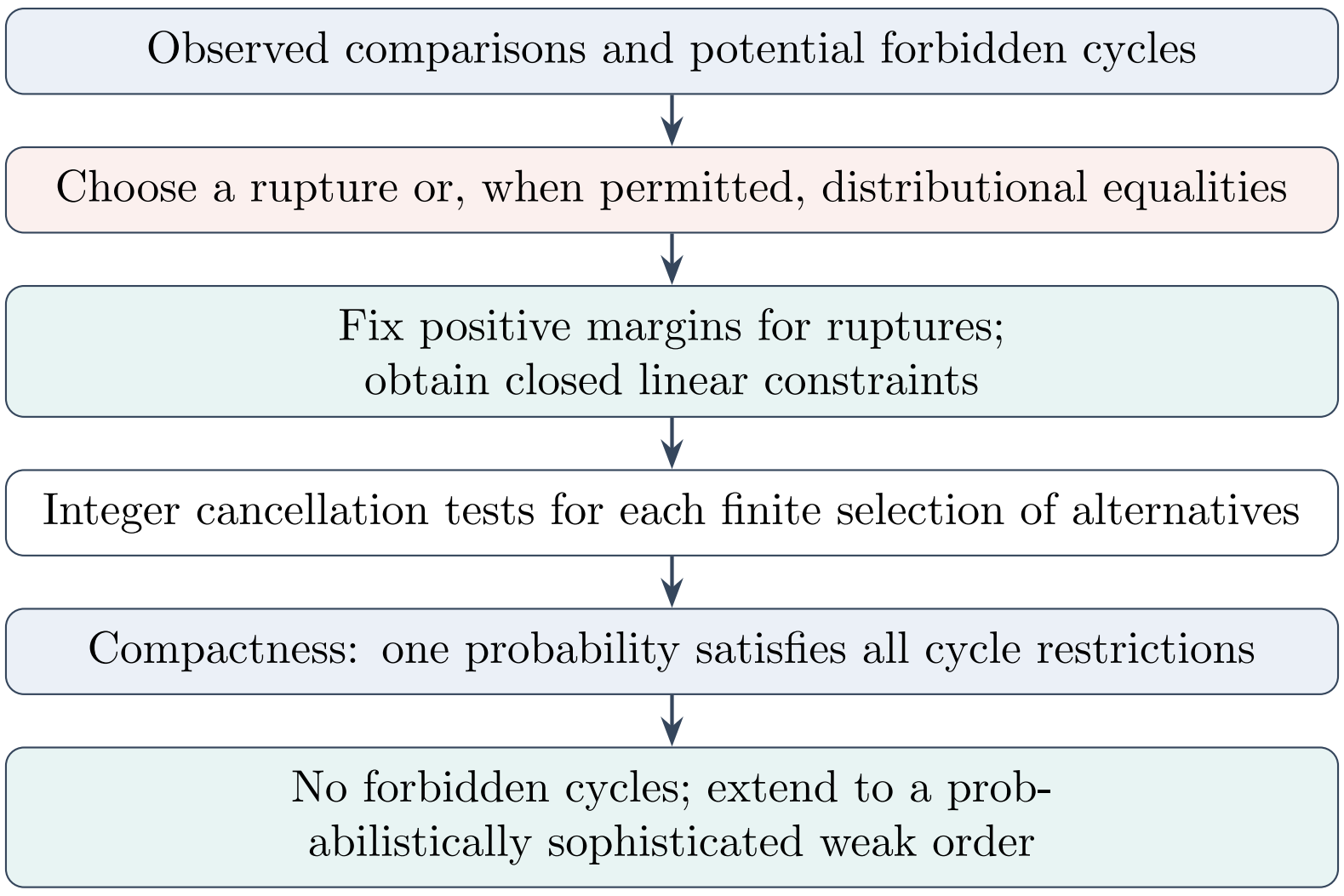

This example illustrates the disjunctive step of the proof strategy outlined in the introduction. Figure~\ref{fig:strategy} provides a roadmap for the formal construction that follows.

We now formalize the cycle alternatives and the cancellation test.
A potential cycle is a finite closed directed walk whose edges are labelled either revealed (and belong to $R$) or hypothetical dominance (any pair of acts). A revealed edge in $P$ is marked strict. Use all such labelled walks on $O$, denoted by $\mathcal C$. Labels are chosen independently for each edge occurrence; an edge belonging to both relations may carry either label. For a cycle $C$, let $H_C$ be the list of triples $(f,g,t)$ for hypothetical edge occurrences $(f,g)$ of $C$ and $t\in J(f,g)$. The family of walks may be infinite even for finite data; the finite algorithm avoids enumerating it.

Why not simply break every potential cycle? Consider the two possibilities:
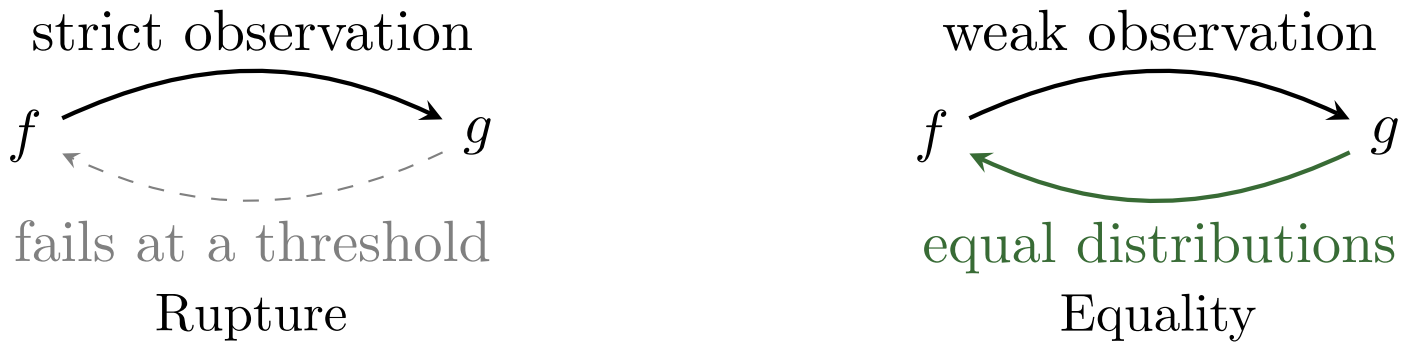
\begin{center}
\begin{tikzpicture}[>=stealth]
\node (a) at (0,0) {$f$}; \node (b) at (3,0) {$g$};
\draw[->,thick] (a) to[bend left=25] node[above] {strict observation} (b);
\draw[->,dashed,gray] (b) to[bend left=25] node[below] {fails at a threshold} (a);
\node at (1.5,-1.2) {\small Rupture};
\node (c) at (6,0) {$f$}; \node (d) at (9,0) {$g$};
\draw[->,thick] (c) to[bend left=25] node[above] {weak observation} (d);
\draw[->,thick,insightgreen] (d) to[bend left=25] node[below] {equal distributions} (c);
\node at (7.5,-1.2) {\small Equality};
\end{tikzpicture}
\end{center}
The second possibility is admissible only if no observed edge is strict and all hypothetical dominance edges are distributional equalities.

There are two ways to prevent this cycle from contradicting rationalization. A rupture alternative selects one $(f,g,t)\in H_C$ and requires $\mu(-d_{fg,t})>0$. If the cycle has no strict revealed edge, a second kind of alternative is permitted: require $\mu(d_{fg,t})=0$ for every entry of $H_C$. In this case all hypothetical edges are distributional indifferences. An empty list of equality requirements is allowed. A purely revealed strict cycle has no alternatives.

The difficulty with passing from finite families to the whole family is that strictness can disappear in the limit: $1/N>0$ but $1/N\to0$. Fixing a positive margin $\delta_C=1/n_C$ for each cycle before choosing finite families changes the argument:
\[
\text{Fixed margins}\ \longrightarrow\ \text{Closed constraints}\ \longrightarrow\ \text{Compactness}.
\]
The selected alternatives may change with the finite family; the margins may not. There is no requirement that the margins have a common positive lower bound.

Assign a positive integer $n_C$ to each cycle. Replace each rupture requirement by $\mu(-d_{fg,t})\ge1/n_C$, and express each equality as two weak inequalities. Every alternative is now a finite list of pairs $(q,a)$ with $q$ a difference of indicators and $a\in\{0,1/n_C\}$.

\paragraph{Disjunctive Archimedean Cancellation (DAC).} There exists a family $(n_C)_{C\in\mathcal C}$ of positive integers such that for every finite subset of cycles, one can select one admissible alternative per cycle whose combined list $(q_j,a_j)_{j=1}^m$ satisfies
\begin{equation}\label{eq:dac}
\max_{s\in S}\sum_{j=1}^m k_jq_j(s)\ \ge\ \sum_{j=1}^m k_ja_j
\qquad\text{for every }(k_1,\ldots,k_m)\in\mathbb N_0^m.
\end{equation}
Empty lists satisfy the inequality. The maximum exists because the functions are simple. Notice the order of quantifiers: the indices are fixed globally, but the alternatives are selected for each finite set of cycles and before the integer coefficients are quantified over.

To pass from finite collections of cycle alternatives to the general characterization, we first record the finite separation argument.
\begin{proposition}[Finite cancellation lemma (Scott-type separation)]\label{pr:finite}
The following classical linear-separation argument (see \citealp{scott}) is included for completeness. For a finite list of measurable simple functions $q_j$ and real bounds $a_j$, a finitely additive probability satisfying $\mu(q_j)\ge a_j$ for all $j$ exists if and only if \eqref{eq:dac} holds for all nonnegative integer coefficients.
\end{proposition}
\begin{proof}
Necessity follows by integrating the linear combination. For sufficiency the empty list is trivial. Partition $S$ into finitely many nonempty measurable cells on which all $q_j$ are constant, and select one representative $s_l$ per cell. Let $V$ be the convex hull of the vectors $(q_j(s_l))_j$ and $U=a+\mathbb R_+^m$. If these sets are disjoint, compactness of $V$ and closedness of $U$ give strict separation by a vector $\lambda$ with
\[
\max_{v\in V}\lambda\cdot v<\inf_{u\in U}\lambda\cdot u.
\]
Since the right side must be finite below, $\lambda\ge0$ coordinatewise. Strictness and continuity allow approximation by a nonnegative rational vector; multiplication by a common denominator contradicts \eqref{eq:dac}. Thus $V\cap U\ne\varnothing$. Its convex coefficients define a probability supported on the cell representatives satisfying all bounds.
\end{proof}

The following theorem replaces the existential search over probabilities by integer cancellation certificates for finite selections of cycle alternatives.
\begin{theorem}[Main characterization]\label{th:main}
The observations $(R,P)$ admit a probabilistically sophisticated rationalization if and only if DAC holds.
\end{theorem}
\begin{proof}
Suppose first that a rationalization exists. For each potential cycle either a hypothetical dominance fails, or all hypothetical dominances hold. In the former case select a strictly negative tail difference and an integer margin small enough to preserve its sign. In the latter case Theorem~\ref{th:cycle} implies that there is no strict revealed edge and all hypothetical edges are distributional equalities; choose that alternative and any positive integer. Each finite selection of these alternatives satisfies \eqref{eq:dac} by integration.

Conversely, assume DAC. The set $\M$ is a closed subset of the compact product $[0,1]^\A$: normalization and finite additivity are closed coordinate equations. For each cycle $C$ let $K_C$ consist of probabilities satisfying at least one of its alternatives with the prescribed margin. Each $K_C$ is closed, as it is a finite union of finite intersections of closed coordinate inequalities. DAC and Proposition~\ref{pr:finite} imply the finite intersection property for the family $(K_C)$. Compactness yields $\mu\in\bigcap_C K_C$. If a forbidden cycle exists on $O$, label one of its strict edges revealed if it belongs to $P$, or hypothetical if it belongs to $D_\mu^+$. Label all remaining edges by any applicable relation. No rupture can hold because all hypothetical edges are actual dominance edges. If the designated edge is in $P$, the equality alternative is unavailable; otherwise the designated strict dominance edge makes that alternative false. This contradicts membership in $K_C$. Proposition~\ref{pr:obs} excludes forbidden cycles on the entire domain. Thus no forbidden cycle exists. Theorem~\ref{th:cycle} completes the proof.
\end{proof}

DAC is not itself an effective finite-data algorithm: it quantifies over arbitrarily long labelled walks. The algorithm in the preceding section serves that purpose. To understand the inequality, suppose that a single selected alternative requires $\mu(A)-\mu(B)\ge1/n$. If $A\subseteq B$, the left side of \eqref{eq:dac} with coefficient one is at most zero. The alternative is impossible. With several requirements the integer coefficients allow us to detect contradictions that are not visible one at a time.

\begin{example}[A cancellation certificate from observations]
Use the acts in Example~\ref{ex:three} and add strict comparisons $\1_{\{s_2\}}\succ\1_{\{s_1\}}$ and $\1_{\{s_2\}}\succ\1_{\{s_3\}}$. The latter require $p_2>p_1$ and $p_2>p_3$. The two rupture alternatives for the original pair require $p_1>p_2$ or $p_3>p_2$. Let $C$ be the two-edge cycle for the original comparison, and $C',C''$ the two-edge cycles for the two indicator comparisons. For the finite subset $\{C,C',C''\}$, the first branch gives $0\ge 1/n_C+1/n_{C'}>0$ and the second gives $0\ge 1/n_C+1/n_{C''}>0$. The integer coefficients are both one. Thus every branch fails, for any positive margins.
\end{example}
\begin{example}[Why unit coefficients do not suffice]
On five states take three indicator-act strict comparisons whose forced tail differences are the rows of the following matrix:
\[
Q=\begin{pmatrix}0&-1&0&1&-1\\-1&1&1&-1&0\\1&1&-1&-1&0\end{pmatrix}.
\]
For row $q_i$, observe $\1_{\{q_i=1\}}\succ\1_{\{q_i=-1\}}$. Equal or reversed event probabilities would contradict strict preference, so each comparison requires $\mu(q_i)>0$. For every nonempty subset of the three rows the maximum of their sum is at least one (the seven maxima, in the order $1,2,3,12,13,23,123$, are $1,1,1,1,1,2,1$). Consequently all zero--one coefficient tests pass when the three margins are $1/4$. Yet $2q_1+q_2+q_3\le0$ pointwise, so the integer coefficient vector $(2,1,1)$ violates cancellation for any positive margins. This shows why unit coefficients alone cannot test even a selected list of rupture requirements. It does not claim that every other cycle in the full dataset passes a unit-coefficient test.
\end{example}
\section{The qualitative-probability route}\label{sec:qp}
Write $A\succeq_E B$ for a total event preorder. Theorem 1 of \citet{chateauneuf} states that it is represented by a finitely additive probability, in the sense $A\succeq_E B\iff\mu(A)\ge\mu(B)$, precisely when it satisfies the following three conditions (with the order orientation adapted to ours):
\begin{enumerate}
\item Well boundedness: $S\succ_E\varnothing$ and $S\succeq_E A\succeq_E\varnothing$ for every event.
\item Weak Archimedeanness: for each $A\succ_E B$, there is a positive integer $N_{AB}$ such that whenever $k\1_S-n(\1_A-\1_B)=\sum_i(\1_{C_i}-\1_{D_i})$, with $k\ge0$, $n\ge1$ integers and a finite list $C_i\succeq_E D_i$, one has $k/n>1/N_{AB}$.
\item Perfect separability: there is a countable family of events such that between any strictly ordered pair there is an event of the family, allowing either endpoint.
\end{enumerate}
For such an event order, define $fD_Eg$ if $\{f\ge t\}\succeq_E\{g\ge t\}$ for every $t\in J(f,g)$. Its asymmetric part $D_E^+$ requires at least one strict event comparison in addition to all the weak ones. We can now state the qualitative counterpart of the cycle test.
\begin{corollary}[Qualitative extension]
Rationalizability is equivalent to the existence of a total event preorder satisfying these three conditions whose cumulative dominance passes the cycle test on observed acts.
\end{corollary}
\begin{proof}
For necessity, order events according to a rationalizing probability. Well boundedness and weak Archimedeanness follow by normalization and integration of the displayed indicator identity, choosing $1/N_{AB}<\mu(A)-\mu(B)$. For perfect separability, choose a countable dense subset of the range $E=\mu(\A)$ in its relative topology and adjoin every upper endpoint $y\in E$ of a nonempty gap $(x,y)$ with $x\in E$ and $(x,y)\cap E=\varnothing$. There are at most countably many such gaps, since their interiors are disjoint and each contains a rational. Every strict pair of range values either has a dense-set point strictly between them or has its upper endpoint in the enlarged set. Choose one event for each selected value. This proves perfect separability. The cycle condition follows from the rationalization. Conversely, Chateauneuf's theorem supplies an agreeing probability, so the qualitative dominance relation equals its stochastic dominance relation, including the strict part. Apply Proposition~\ref{pr:obs} and Theorem~\ref{th:cycle}.
\end{proof}
This is an application of the existing representation theorem, not a new qualitative probability theorem. Both routes involve infinite families of restrictions in general. DAC avoids specifying a full event order but introduces global margins and disjunctions. For finite data our explicit algorithm only needs comparisons of observed tails, not an enumeration of all event orders.

\begingroup
\paragraph{Relation to the Sarin--Wakker route.} Let $\succeq$ be a weak order on acts and let $\succeq^{\cdot}$ be the likelihood relation derived from two-consequence acts. Theorem~5 of \citet{sarin} states that $\succeq$ is probabilistically sophisticated, with strict stochastic dominance, if and only if cumulative dominance holds and $\succeq^{\cdot}$ satisfies the conditions of \citet{chateauneuf}. For a weak order this settles the question in full generality, and, via \citet{cj}, also when the probability is required to be countably additive. For revealed preference the order is not given. No transitivity assumption on the observed relation is needed: the cycle criterion uses its transitive closure together with dominance. The Chateauneuf conditions apply once a total event preorder is available. What has to be adapted is cumulative dominance, which presupposes completeness. The cycle condition of Theorem~\ref{th:cycle} is that adaptation, and it reduces to cumulative dominance when the data are complete:
\begin{proposition}[Complete case]\label{pr:complete}
Let $R$ be a weak order on $\F$ with strict part $P$ and let $\mu\in\M$. No finite directed cycle in $R\cup D_\mu$ contains an edge in $P\cup D_\mu^+$ if and only if $fD_\mu g$ implies $fRg$ and $fD_\mu^+g$ implies $fPg$ (cumulative dominance with respect to $\mu$). In that case $\mu(A)\ge\mu(B)$ if and only if $\1_A\mathrel R\1_B$.
\end{proposition}
\begin{proof}
Suppose no forbidden cycle exists and $fD_\mu g$. If $fRg$ failed, completeness would give $gPf$, and the edges $f\to g$ (dominance) and $g\to f$ ($P$) form a forbidden cycle. So $fRg$. If moreover $fD_\mu^+g$ but $gRf$, then $f\to g$ and $g\to f$ form a forbidden cycle. So $fPg$. Conversely, if cumulative dominance holds then $D_\mu\subseteq R$ and $D_\mu^+\subseteq P$, so every cycle in $R\cup D_\mu$ is a cycle of $R$. By transitivity of $R$ all its vertices are $R$-equivalent, and no edge of $P$ can lie on it. Finally, $\mu(A)\ge\mu(B)$ gives $\1_AD_\mu\1_B$, hence $\1_AR\1_B$. If $\mu(A)<\mu(B)$ then $\1_BD_\mu^+\1_A$, hence $\1_BP\1_A$ and $\1_AR\1_B$ fails.
\end{proof}
For complete $R$, the last assertion identifies the likelihood order derived from indicator acts with the order represented by $\mu$. Thus cumulative dominance with respect to that likelihood order coincides with the fixed-probability condition in Proposition~\ref{pr:complete}, connecting our cycle criterion to Lemma~1 of \citet{sarin}. For incomplete $R$ the derived event relation need not be complete, whereas \citet{chateauneuf} assumes a total preorder. The Corollary above handles this by choosing a total event preorder satisfying the three representation conditions, which is where an existential quantifier enters. In this form the Archimedean requirement sits entirely in the three conditions on $\succeq_E$, while in DAC it appears as the global margins $n_C$. Both formulations give arbitrary algebras. The difference is that DAC uses indicator inequalities constructed from the observations and quantifies over integer margins and disjunctive alternatives, without specifying an unobserved total event order. \citet{chateauneuf} reports an earlier treatment of partial event preorders in his 1981 thesis using a stronger Archimedean condition. We have not examined that thesis. Whether such a direct event-relation criterion can replace the total-preorder representation step in our act-based problem remains open here; such a criterion might provide an alternative proof of Theorem~\ref{th:main}. We also do not derive a primitive behavioral characterization of countably additive rationalization for incomplete data.
\endgroup

\paragraph{An intermediate case: complete information on binary bets.}
Full preference completeness is stronger than necessary to avoid searching over event orders. Suppose that for every pair of events $A,B$, at least one of $\1_A R\1_B$ and $\1_B R\1_A$ is observed, and that whenever exactly one holds it is recorded as strict in $P$. Define $A\succeq_E B$ by $\1_A R\1_B$. Then rationalizability is equivalent to (i) this relation being a total preorder satisfying the three conditions above and (ii) the absence of a forbidden cycle in $R\cup D_E$, with strict edges in $P\cup D_E^+$. Indeed, in any rationalization the observed binary comparisons determine the event order exactly: a reversed strict probability comparison contradicts a weak observation, and a probability tie contradicts a strict observation. Conversely, (i) supplies an agreeing probability and (ii) applies Theorem~\ref{th:cycle}. Preferences between all other acts may remain incomplete. Thus this special case removes the existential search over event orders, but not the need to check cycles. This observation was suggested by an independent AI-assisted exploration and is a direct specialization of the qualitative extension above.

\section{Why the Archimedean qualification matters}
The preceding proof uses compactness only after replacing strict inequalities by closed constraints. Without fixed margins, a sequence of feasible beliefs can converge to a belief that violates a strict observation. The following example makes this issue concrete. DAC uses a fixed positive margin for each cycle, rather than a margin that may shrink whenever new observations are included. The difference is essential on infinite event algebras.
\begin{example}[Finite consistency without global consistency]\label{ex:inf}
On $S=\mathbb N$ with $\A=2^S$, observe that all singleton indicator acts are indifferent and that each is strictly preferred to zero. Every finite set of these observations is rationalizable by a probability giving equal positive mass summing to one to the finitely many states mentioned (or any probability if none are mentioned), together with ordinary expected value. Globally, strict stochastic dominance and distributional invariance require all singleton probabilities to equal a common $c>0$. Finite additivity then gives $nc\le1$ for every $n$, impossible over the reals. In particular, a margin attached to the first singleton's strict comparison cannot be maintained over all finite subsystems. This illustrates the classical Archimedean obstruction in qualitative probability \citep{cj}.
\end{example}
The obstruction disappears when the event algebra is finite, even if the number of observations is infinite.
\begin{corollary}[Finite event algebras]\label{co:finite}
If $\A$ is finite, rationalizability of every finite subset of the observations implies rationalizability of all observations, even if there are infinitely many observed acts.
\end{corollary}
\begin{proof}
Only finitely many qualitative weak orders on $\A$ can be induced by probabilities. For each finite set of observations take the nonempty set of such orders allowing a rationalization. These sets have the finite intersection property. A common order exists and any probability representing it induces the same weak and strict dominance relations. A contradictory cycle for the entire data would involve only finitely many observations, contrary to the choice of the order. Apply Theorem~\ref{th:cycle}.
\end{proof}

\section{What finite-subset rationalizability does imply}
Example~\ref{ex:inf} suggests that finite consistency may allow infinitesimal probabilities. The following result makes that statement precise. For an ordered field extending $\mathbb R$, distributions are finite-support mass functions with values in that field and dominance is defined by its order. A field-valued rationalization consists of a nonnegative normalized finitely additive field-valued probability and a weak order on the induced distributions preserving $R$ weakly, $P$ strictly, and strict dominance strictly. No field-valued utility is required.
\begin{theorem}[Ordered-field rationalization]\label{th:field}
Every finite subset of the observations is rationalizable over the reals if and only if all observations admit a cumulative-dominance rationalization by a finitely additive probability taking values in an ordered field extension of $\mathbb R$.
\end{theorem}
\begin{proof}
Index real rationalizing probabilities by finite sets of observations and take an ultrafilter containing every set of indices extending a fixed finite set. Their ultrapower defines an ordered field and a nonnegative, normalized, finitely additive probability. Any forbidden cycle uses finitely many observations and finitely many comparisons of tail probabilities. On an ultrafilter-large set of indices its cycle condition holds. Finite Boolean combinations of the relevant inequalities are preserved in the ultrapower. Hence no forbidden cycle exists for the field-valued probability. The proof of Theorem~\ref{th:cycle} applies unchanged.

Conversely, fix finitely many observed acts and take the finite partition generated by their level sets. Record the signs of all differences of probabilities of unions of its atoms under the field-valued probability. The resulting finite system of rational linear equalities and strict or weak inequalities is feasible over the ordered field, hence over $\mathbb R$ (by elimination of linear inequalities, which works over any ordered field). A real probability on the partition therefore induces the same dominance comparisons on the observed acts. Extend it to $\A$ by choosing one state in each nonempty atom. By Proposition~\ref{pr:obs}, the cycle condition holds on the whole act space, and Theorem~\ref{th:cycle} gives a real rationalization of the finite data.
\end{proof}

\section{Countable additivity and numerical utility}
The existence of real probabilities does not imply countable additivity. Nor does a complete, stochastically monotone preference necessarily have a real utility representation. These are distinct requirements.
For countable additivity on a sigma-algebra, continuity at the empty set is an additional requirement on the rationalizing probability. DAC alone does not impose it. We do not claim a primitive behavioral characterization of that requirement. For numerical utility, the following standard upper-set criterion records the separate order-theoretic issue.
\begin{proposition}[Numerical rationalization]\label{pr:num}
Fix a probability satisfying Theorem~\ref{th:cycle}. Let $T$ be the induced reflexive transitive closure on distributions of weak revealed comparisons and weak dominance, and let $Q$ be the required strict comparisons (revealed or dominance). A real function preserving $T$ weakly and $Q$ strictly exists if and only if there is a countable family of $T$-upper sets $U_n$ such that for every $aQb$ some $U_n$ contains $a$ but not $b$.
\end{proposition}
\begin{proof}
Given a real utility, its strict rational upper level sets have the required properties. Conversely, $V(z)=\sum_{n\ge1}2^{-n}\1_{U_n}(z)$ is weakly increasing along $T$ and strictly increasing along each edge in $Q$.
\end{proof}
In particular, countability of the admissible distributions suffices: enumerate the strict edges and use the principal upper set of the preferred endpoint of each. Countable algebras and countable consequence sets give one such setting for simple acts.
\begin{example}[Ordinal but not numerical rationalization]
On two equally likely states consider acts $(x,y)$ with $x\in[0,1]$ and $y\in[2,3]$. Observe all strict lexicographic comparisons, prioritizing $x$. These are compatible with dominance at the stated probability. Chains of dominance through unobserved acts collapse by transitivity, so Theorem~\ref{th:cycle} provides a rationalization. Any numerical rationalization, at any probability, would have to assign pairwise disjoint nonempty open intervals $(V(x,2),V(x,3))$ to every $x\in[0,1]$. Each contains a distinct rational, an impossibility. Thus even a finite state space need not guarantee numerical utility for arbitrary infinite observations.
\end{example}
\begin{figure}[H]
\centering
\begin{tikzpicture}[node distance=7mm,>=Stealth, every node/.style={font=\small}, block/.style={draw,rounded corners,minimum width=9cm,minimum height=9mm,align=center}]
\node[block,fill=slate!10] (a) {Finite-subset rationalizability};
\node[block,fill=deepblue!12,below=of a] (b) {Ordered-field-valued beliefs};
\node[block,fill=teal!15,below=13mm of b] (c) {Real finitely additive beliefs and a weak order};
\node[block,fill=coral!14,below=13mm of c] (d) {Countably additive beliefs};
\draw[<->,thick] (a)--(b);\draw[<-,thick] (b)--(c);\draw[<-,thick] (c)--(d);
\end{tikzpicture}
\caption{Implications between forms of rationalizability; reverse implications need not hold. Numerical utility requires a separate countable separation condition.}
\end{figure}
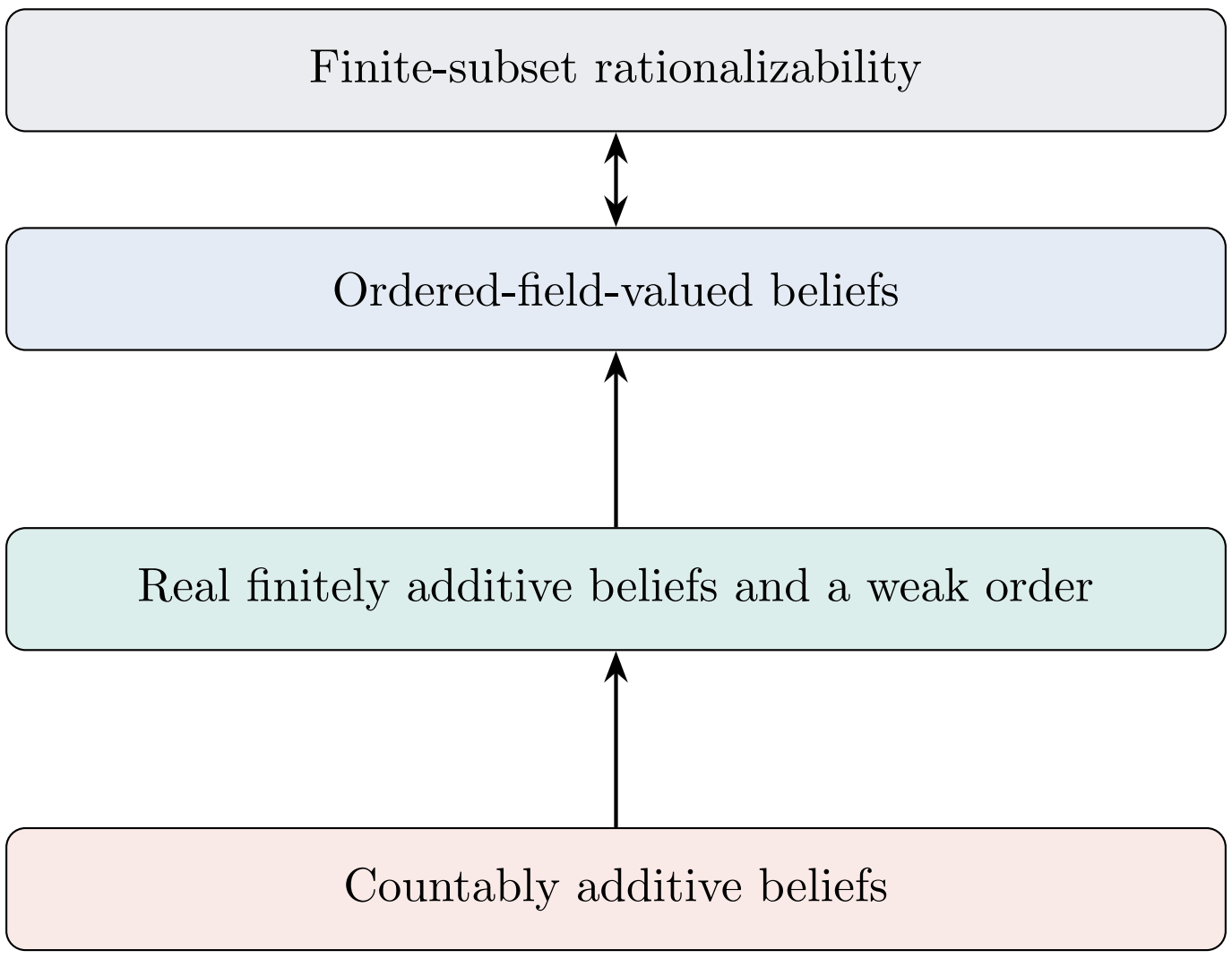
\section{Concluding remarks}
Theorem 5 of \citet{sarin} characterizes probabilistic sophistication of a complete preference through cumulative dominance and qualitative probability, \wk{in full generality, so the weak-order case is closed}. Here the preference is not given. Theorem~\ref{th:main} extends the characterization to incomplete observations. The analysis does not assume that state-space generality automatically supplies numerical utility, nor does it treat finite consistency as sufficient in the absence of Archimedean restrictions. The finite-data algorithm and NP-completeness theorem distinguish decidability from computational tractability. An important remaining question is whether the global family of margins can be replaced by a more elementary behavioral axiom on structured choice domains. Appendix~\ref{app:anatomy} reconstructs the proof strategy, including the obstacles that motivated branching, globally fixed margins and the distinction between real and ordered-field-valued beliefs.

\FloatBarrier
\clearpage
\FloatBarrier
\section*{Declaration of generative AI use}
Generative AI was used to develop mathematical arguments and draft the manuscript. The author guided the exposition and checked the arguments with AI-assisted review and formal verification of selected technical results in Lean 4. These checks do not constitute a formal verification of the entire manuscript. The author takes full responsibility for the content, accuracy, and conclusions of this work. Appendix~\ref{app:anatomy} describes the scope of the mathematical reconstruction and the formal checks.

\clearpage
\appendix
\section{Anatomy of a Proof: from cumulative dominance to DAC}
\label{app:anatomy}
\noindent\emph{A methodological reconstruction of an AI-assisted mathematical investigation.}

This appendix explains the mathematical choices behind the paper, including tempting but invalid shortcuts and the role of small exact examples. It is based on the surviving manuscript versions and Lean source files, not on a complete chronological transcript. In particular, the examples explicitly identified as retrospective diagnostics are new explanatory checks rather than claimed records of experiments performed during the original discovery.

\subsection{The starting question: what is missing from complete preferences?}
The starting point was the general characterization of \citet{sarin}. For a complete preference, cumulative dominance and the conditions for a qualitative probability representation already give probabilistic sophistication. The unresolved problem considered here is an inverse one: given only revealed comparisons of acts, can we find a probability and a complete preference compatible with them? The distinction is essential. Applying the Sarin--Wakker theorem directly requires an event order that the observations may not determine. Moreover, treating every absence of a revealed comparison as strict preference in the opposite direction would create information not present in the data.

The initial surviving manuscript of November 28, 2026, already contains a cycle-extension theorem, disjunctive cancellation, and the distinction between finite and global rationalizability. A further version from the same date develops the finite algorithm, the complexity result, and an explicit comparison with the qualitative-probability route. The December 1 version improves the notation, economic examples, and separation of the logical steps. These checkpoints establish the evolution of the written results; they do not establish the exact order in which every idea was discovered.

\subsection{Fix the belief before searching for preferences}
It is useful to separate two unknowns: the probability and the weak order. With a fixed belief, the analyst knows all dominance edges. Draw every required weak comparison as an arrow from the better act to the worse one, and distinguish the edges required to be strict. A cycle of weak edges is harmless: all its vertices may lie in a single indifference class. A cycle with a strict edge is impossible.

The first proof decision is therefore to take the reflexive transitive closure of the combined graph and identify mutually reachable vertices. The quotient has a partial order; an order extension supplies a complete preorder without assigning arbitrary numbers to the acts. Equal distributions already have edges in both directions, so the resulting order depends only on distributions. This is the content of Theorem~\ref{th:cycle}, using classical order-extension results rather than a new theorem about partial orders.

The next reduction is computationally useful: a sequence of dominance edges between revealed edges can be collapsed by transitivity, preserving strictness. Consequently only endpoints of observations are needed for the cycle test (Proposition~\ref{pr:obs}). This prevents the infinite set of unobserved acts from making the finite-data problem artificially intractable.

\subsection{A failed convexity shortcut: branching is unavoidable}
The three-state example (Example~\ref{ex:three}) supplies a particularly informative diagnostic. A strict preference for $f=(2,0,1)$ over $g=(1,2,0)$ is consistent with a belief if and only if
\[
 p_1>p_2\quad\text{or}\quad p_3>p_2.
\]
An initially attractive simplification would be to assign one conjunctive family of inequalities directly to the observations and then invoke ordinary linear separation. The following exact calculation shows why a conjunction in the probability variables cannot work.
\begin{center}
\begin{tabular}{lccccl}
\toprule
Belief & $p_1$ & $p_2$ & $p_3$ & Maximum tail difference & Status\\
\midrule
$u$ & $.50$ & $.49$ & $.01$ & $.01$ & feasible\\
$v$ & $.01$ & $.49$ & $.50$ & $.01$ & feasible\\
$(u+v)/2$ & $.255$ & $.49$ & $.255$ & $-.235$ & infeasible\\
\bottomrule
\end{tabular}
\end{center}
The maximum in the table is over the two nontrivial tail differences $p_1-p_2$ and $p_3-p_2$. This is an exact obstruction to convexity, not a numerical suggestion. It does not exclude a mixed-integer formulation or a union of convex feasible sets. The proper intermediary is a family of alternatives, each of which is amenable to linear separation.

The distinction transfers from a single comparison to the entire dataset: rather than committing in advance to a full qualitative event order, construct one disjunction for each potential cycle. Ordinary cancellation can then operate \emph{within} a selected branch.

\subsection{Why it is wrong to break every cycle}
There is a second possible shortcut: demand that at least one hypothetical dominance edge in each cycle fail. It would exclude feasible indifference observations. Suppose, for example, that $f$ and $g$ have the same distribution under a candidate belief and the data record only $fRg$. The two-edge walk $f\to g\to f$, whose second edge is hypothetical dominance, is harmless. No tail difference can rupture its second edge.

The logical test is particularly transparent when the tail differences of the hypothetical edges are denoted by $d_1,\ldots,d_m$, and $s$ records whether a revealed strict edge is present. A potential cycle is forbidden exactly when
\[
 (\forall i,\ d_i\ge0)\quad\text{and}\quad
 \bigl(s\ \text{or}\ \exists i,\ d_i>0\bigr).
\]
Negating this statement leads to precisely two admissible possibilities:
\[
 (\exists i,\ d_i<0)\quad\text{or}\quad
 (\neg s\ \text{and}\ \forall i,\ d_i=0).
\]
These are the rupture and equality alternatives. The second disappears when $s$ is true. When the list of hypothetical edges is empty, a purely weak revealed cycle is harmless and a revealed cycle containing a strict comparison is forbidden. The equivalence handles both boundary cases without additional conventions beyond those stated in the paper.

\begin{figure}[H]
\centering
\begin{tikzpicture}[>=Stealth,font=\small,
 decision/.style={draw=slate,rounded corners,fill=slate!6,align=center,inner sep=6pt},
 success/.style={draw=teal,rounded corners,fill=teal!9,align=center,inner sep=6pt},
 failure/.style={draw=coral,rounded corners,fill=coral!9,align=center,inner sep=6pt}]
\node[decision] (q) at (0,0) {Do all hypothetical tails have $d_i\ge0$?};
\node[success] (r) at (-3.4,-1.65) {Rupture\\$d_i<0$ for some $i$};
\node[decision] (s) at (3.0,-1.65) {Strict revealed edge\\or some $d_i>0$?};
\node[success] (e) at (1.15,-3.5) {Equality\\all $d_i=0$};
\node[failure] (f) at (5.0,-3.5) {Forbidden cycle};
\draw[->,thick,slate] (q)--node[midway,above left]{No}(r);
\draw[->,thick,slate] (q)--node[midway,above right]{Yes}(s);
\draw[->,thick,slate] (s)--node[midway,left]{No}(e);
\draw[->,thick,slate] (s)--node[midway,right]{Yes}(f);
\end{tikzpicture}
\caption{The logical boundary between harmless weak cycles and contradictions. This diagnostic shows why an equality branch is necessary.}
\end{figure}
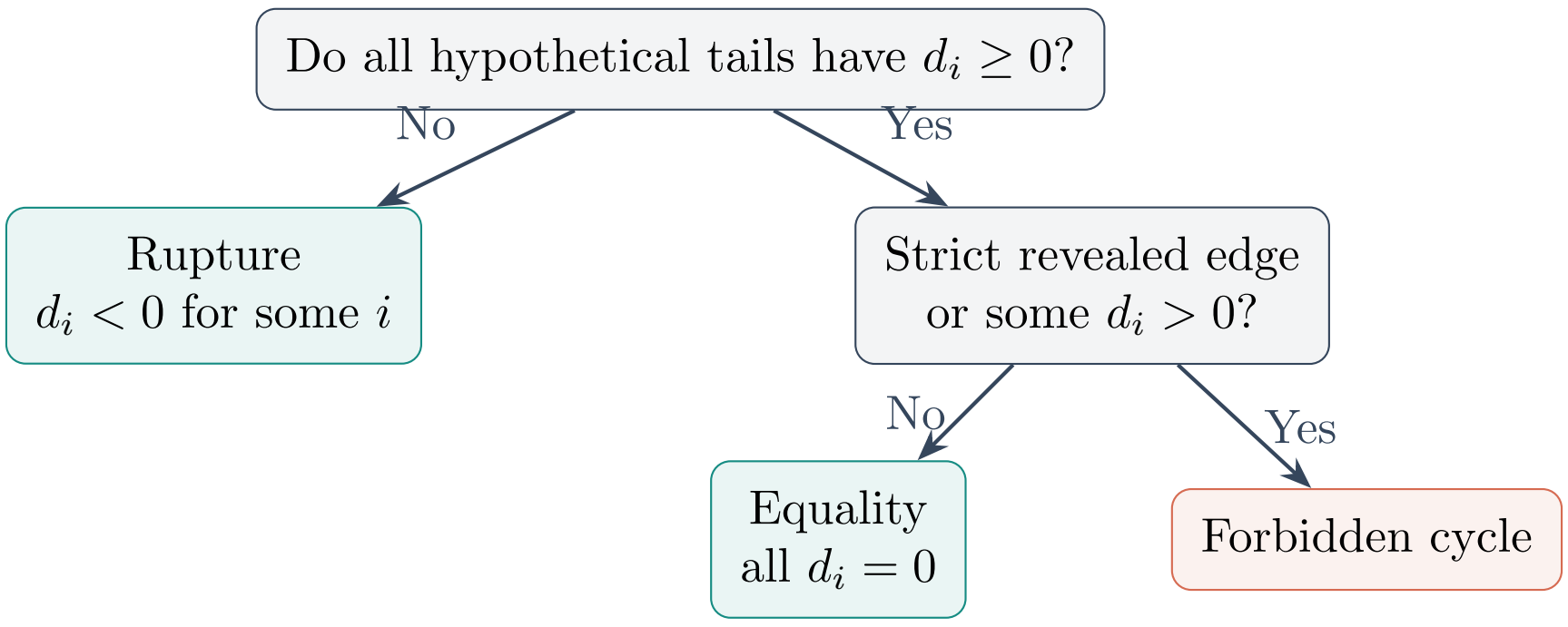

\subsection{The Archimedean obstacle: the order of quantifiers}
After the branching step, the tempting next argument is compactness. The obstacle is strictness. The feasible set of a strict comparison need not be closed in the product space of probabilities. A sequence of strictly positive differences may converge to zero. Example~\ref{ex:inf} is not simply a technical illustration: it rules out the proposed global conclusion based solely on finite consistency.

A finite subsystem of the singleton example can assign mass $1/N$ to each of its $N$ relevant singletons. As $N$ increases, every fixed singleton mass tends to zero. No real probability can assign the same strictly positive mass to every singleton. Hence a finite-system margin is not sufficient if it is chosen after the finite subsystem.

The successful formulation keeps a single positive margin for each potential cycle. To see the structural change, contrast
\[
 \underbrace{\forall F\text{ finite}\;\exists (n_C)_{C\in F}}_{\text{finite consistency}}
 \qquad\text{with}\qquad
 \underbrace{\exists (n_C)_{C\in\mathcal C}\;\forall F\text{ finite}}_{\text{DAC}}.
\]
In each expression the finite subsystem must then select admissible alternatives and pass the cancellation test. The margins in DAC cannot be renegotiated as additional cycles are included, but the alternatives can be selected afresh for any finite family. The resulting closed sets $K_C$ have the finite intersection property, allowing compactness to supply one common real belief.

An equally tempting overcorrection is to impose \emph{one common} positive margin for all cycles. The following retrospective example shows that this would be too strong. On $\mathbb N=\{1,2,\ldots\}$ observe only $\1_{\{k\}}\succ0$ for all $k$. The real probability $\mu(\{k\})=2^{-k}$ and expected value rationalize these observations. A common margin $\delta>0$ on the corresponding two-edge cycles, however, would require $N\delta\le1$ for every $N$. Cycle-specific margins, which may tend to zero, are therefore needed for necessity; globally fixed margins are needed for sufficiency. It is the combination of these two requirements, not a single uniform bound, that resolves the compactness obstacle.

\subsection{Eliminate the probabilities inside each branch}
Fix a finite selection of alternatives with bounds $a_j$ and simple functions $q_j$. The vector of feasible integrals is the convex hull of finitely many vectors of pointwise values. This holds on arbitrary state spaces because the common level-set partition of finitely many simple functions has finitely many nonempty cells.

The strict separating hyperplane of Proposition~\ref{pr:finite} has nonnegative coefficients: the opposite set is an upper orthant, and a negative coefficient would make its infimum $-\infty$. The strict separation allows a rational approximation of the separating vector. Clearing denominators converts it into a finite nonnegative integer combination, precisely the certificate used in DAC. Neither the separation theorem nor integer cancellation is new by itself; what matters is the selection of the constraints to which it is applied.

The two contradictory indicator comparisons in the example following Theorem~\ref{th:main} already yield a certificate with coefficients one. But a search limited to zero--one coefficients would not be sound in general. The three-row matrix in the subsequent example shows that every nonempty subset-sum test can pass while the vector $(2,1,1)$ gives a contradiction. This is an exact test of the certificate family, not a claim about empirical frequencies of such obstructions.

\subsection{From logical branches to computational complexity}
The finite partition makes every tail difference a vector with entries in $\{-1,0,1\}$. Its sign determines the dominance graph. Thus a sign pattern, followed by a linear feasibility test and a graph test for strict cycles, is a finite certificate. This is a different approach from enumerating hypothetical cycles, which can have arbitrarily long repeated walks even when the observed set is finite.

The disjunction also suggests the complexity reduction. One wants a single revealed comparison to encode three literal inequalities, not three independent revealed comparisons. Two states per Boolean variable encode truth by the sign of their mass difference. Each literal in a clause is then assigned a distinct payoff threshold. At threshold $r$, only the two states assigned to that literal contribute to the tail difference; pairs assigned to lower thresholds contribute zero and pairs assigned to higher thresholds contribute equally. A strict comparison demands that at least one of these three differences be positive.

The remaining obstacle is interaction among clauses. Placing their consequences in disjoint ordered blocks makes every cross-block dominance arrow point in one direction, so a forbidden cycle cannot combine comparisons from different clauses. The same probability must nevertheless satisfy every clause. Both directions of the reduction then follow: a satisfying assignment gives positive masses in the ratio $2:1$ for each variable, and a rationalizing belief decodes a satisfying assignment by comparing the two masses. This explains the roles of the four available consequences per act, the growing common consequence set, and the use of disjoint strict pairs. The complexity theorem does not extend automatically to fixed four-consequence universes or to observations from linear budgets.

\subsection{Finite consistency, infinitesimals and separate representation problems}
Once finite consistency over the reals is known to be weaker than DAC, it is natural to ask what it \emph{does} imply. The ordered-field theorem retains the signs of all finitely many relevant comparisons through an ultrapower. In the singleton example, equal strictly positive infinitesimal masses are compatible with finite additivity: their finite sums do not breach normalization. This changes the codomain of beliefs rather than pretending that strict constraints are preserved by an ordinary real limit.

To see a second distinction, consider the following retrospective diagnostic for countable additivity. On $\mathbb N$ with its power-set event algebra, require every singleton indicator to be indifferent to zero, and use the usual consequence order. A nonprincipal ultrafilter supplies a zero--one finitely additive probability that gives mass zero to each singleton and mass one to $\mathbb N$; expected value for simple acts then rationalizes these observations. A countably additive probability with the same singleton masses cannot exist. Thus real-valued finite additivity and countable additivity must not be conflated.

An early draft explored appending bounds $\mu(A_n)\le b_n\downarrow0$ for each sequence $A_n\downarrow\varnothing$. Fixing those bounds globally and adding them to finite cancellation lists would enforce continuity at the empty set via the same separation and compactness method. This is an augmentation by probability-side continuity requirements, however, not a new primitive behavioral axiom. The final exposition keeps the more demanding question of a behavioral characterization separate.

Similarly, an ordinal extension is not automatically real-valued utility. The lexicographic example in the section on countable additivity and numerical utility excludes numerical representation even on a two-state space when observations are infinite. For finite data the construction of Proposition~\ref{pr:finiteutility} gives numerical utility without changing beliefs, whereas continuity or a representation of intrinsically incomplete preferences is another research problem.

\subsection{Scope of the formal verification}
The consolidated Lean 4 source file \texttt{DAC\_Collected.lean} contains substantial checks of the mathematical components of the proof. The following table identifies the relevant declarations and their logical scope. The table is based on inspection of the source and on the earlier formal-verification work; the file was not recompiled for this appendix.

\begin{center}
\small
\begin{tabular}{p{.49\linewidth}p{.42\linewidth}}
\toprule
Lean declaration & Mathematical component\\
\midrule
\texttt{nonnegative\_separator},\newline
\texttt{integer\_cancellation\_excludes\_separator},\newline
\texttt{finite\_cancellation}
& Convex separation and the finite integer certificate rationale.\\[2pt]
\texttt{DAC\_integer\_to\_global}
& Probability-level sufficiency under the stated event and finite cancellation hypotheses.\\[2pt]
\texttt{cycle\_extension},\newline
\texttt{cycle\_alternatives}
& Abstract ordinal extension and the exact rupture/equality logical equivalence.\\[2pt]
\texttt{complete\_case}
& Equivalence of the cycle criterion and dominance inclusion when the order is complete.\\[2pt]
\texttt{tail\_difference},\newline
\texttt{block\_isolation},\newline
\texttt{sat\_iff\_tail\_feasible}
& Clause encoding, payoff block separation, and equivalence with satisfiability of the constructed strict tail constraints.\\
\bottomrule
\end{tabular}
\end{center}
These are theorem-level source declarations for abstracted mathematical objects and stated hypotheses, rather than an end-to-end mechanization of every definition of simple acts and distributions, every reduction in the manuscript, or the entire complexity analysis. No independent replay, verified publication certificate or formal proof of the ordered-field result is asserted here. The paper's analytical arguments remain essential to establishing the claims.

\subsection{What this case study teaches}
The reusable research strategy is to separate belief identification from order extension; test candidate shortcuts against small exact examples; isolate the nonconvex part of the problem; preserve the distinction between strict comparisons and indifference; and determine which quantifiers must precede the compactness argument. The finite-state problem and the infinite-state problem share the same ordinal logic but require different tools for the existence of beliefs.

The author directed the investigation, selected the problems and mathematical scope, assessed the results and requested formal checks. AI tools assisted in exploring arguments, constructing examples, developing the mathematical exposition and generating Lean code. The surviving versions and source files support a reconstruction of the mathematical dependencies, not a complete record of private reasoning or a guarantee about how future proofs will be discovered.

\end{document}